# A cascade-ratio decomposition of neuronal avalanche exponents

Zhonghao Liu[1], Bin Chen[1,2*]

[1]Department of Engineering Mechanics, Zhejiang University, Hangzhou, China

[2]Key Laboratory of Soft Machines and Smart Devices of Zhejiang Province, Hangzhou, China

* To whom correspondence should be addressed: chenb6@zju.edu.cn

## Abstract

Neuronal avalanche exponents are usually read as evidence for critical branching, yet measured values drift. Here we show that the size exponent $\tau$, the duration exponent $\alpha$ and the size–duration slope y are fixed by three ratios of a cascade: a quorum k, an extent amplification q and a temporal stretch $\lambda$, together with an excitability exponent $\gamma$. This gives $\tau-1=\frac{\ln k}{(1+\gamma)\ln q+\ln\lambda}$, $\alpha-1=\frac{\ln k}{\ln\lambda}$ and $y=\frac{\ln Q}{\ln\lambda}$, and the crackling relation $\frac{\alpha-1}{\tau-1}=y$ follows as an identity. The crackling relation was also supported by tests on public recordings. This work suggests that the previous mean-field values ($\tau=3/2$, $\alpha=2$, $y=2$) are not a tuned point but a one-parameter family $k=\lambda=q^{1+\gamma}$. The practical consequence is that being off criticality has different directions, which can be separated by pharmacology or by manipulating connectivity.

In vitro preparations give the size exponent $\tau=1.50$ (Beggs & Plenz, 2003); in vivo and human recordings give $\tau=1.5–1.8$ (Hahn et al., 2010; Arviv et al., 2015). Part of this spread is methodological: subsampling and the choice of time bin bias the estimated branching ratio, and the data are better described by a driven, slightly subcritical state with a branching ratio just below one ($\approx$ 0.98–0.99) than by a critical one (Priesemann et al., 2014). The crackling relation that ties the three exponents, $\tau$, the duration exponent $\alpha$ and the size–duration slope y, given by $\frac{\alpha-1}{\tau-1}=y$ was tested, where $\alpha=1.7$, $\tau=1.6$ and $y=1.3$ were reported (Friedman et al., 2012), which satisfies the relation within their errors, with $\alpha$ being well below the mean-field value of 2 predicted for a critical branching process (Harris, 1963; Zapperi et al., 1995), within the crackling scaling framework (Sethna et al., 2001). What sets the exponents, and how much of their variation is physical rather than methodological, is the question.

Motivated by one recent study of mechanical modulation of the Gutenberg–Richter b-value (Chen et al. 2026; Gutenberg and Richter 1944), we described a cascade of neuronal avalanche by three ratios. A level-i event recruits $s_i$ units, fires at a rate $f_i$ per unit and lasts $T_i$,

$$s_i=s_1q^{i-1},\ f_i=f_1q^{\gamma(i-1)},\ T_i=T_1\lambda^{i-1}, \tag{1}$$

so that its size is $S_i=s_if_iT_i=S_1Q^{i-1}$ with $S_1=s_1f_1T_1$ and $Q=q^{1+\gamma}\lambda$. Meanwhile, escalation to the next level requires a quorum k of co-active sub-avalanches, so the number of events falls geometrically,

$$n_i=n_1k^{-(i-1)}. \tag{2}$$

Eliminating i between Eq. (1) and Eq. (2) gives $N(\geq S)\propto S^{-B}$ with $B=\ln k/\ln Q$, where $N(\geq S)$ is the cumulative number of avalanches whose size is at least S, and hence

$$\tau=1+B,\ \alpha=1+\frac{\ln k}{\ln \lambda},\ y=\frac{\mathrm{d}\ln S}{\mathrm{d}\ln T}=\frac{\ln Q}{\ln \lambda}. \tag{3}$$

Dividing the first two gives the crackling relation as an identity,

$$\frac{\alpha-1}{\tau-1}=\frac{\ln Q}{\ln \lambda}=y. \tag{4}$$

Equation (4) is the standard scaling relation of crackling noise (Sethna et al., 2001; Friedman et al., 2012). Setting Eq. (3) to the previous mean-field values of a critical branching process, $\tau=3/2$, $\alpha=2$ and $y=2$ (Harris, 1963; Zapperi et al., 1995; Friedman et al., 2012), gives the balance condition,

$$k=\lambda=q^{1+\gamma}, \tag{5}$$

which is a one-parameter family rather than a point: fixing q leaves one value of $k=\lambda$. Moving along the family leaves the exponents unchanged. Power laws themselves require no tuning: any $k>1$, $q>1$ and $\lambda>1$ produces one, so it is the exponent, not the power law, that carries information about the state of the network.

The crackling relation (Sethna et al., 2001; Friedman et al., 2012) reproduced within the current theoretical framework was also tested on public multielectrode datasets (Hornauer 2024): two 1020-electrode MaxWell recordings of sorted units (DeePhys example dataset, Zenodo 10635138; 2124 and 1605 units, 897 and 900 s). All spikes were pooled into one population train, without spatial or cell-type information.

Events were detected without a bin grid. The population train was sorted; an avalanche is a maximal run of consecutive spikes whose gaps are all shorter than a quiet period Δ, and it ends at the first gap longer than Δ. The size is the number of spikes in the run and the duration is the time between its first and last spike plus Δ. The quiet period is set as Δ = c × (mean inter-spike interval), with c = 1 and c = 4; the value c = 4 is the conventional choice, close to the 4 ms bin used by Beggs and Plenz (2003) and to the mean inter-event interval used in later work (Shriki et al. 2013). For $N$ sorted spike times, $t_1,\ldots,t_N$ define the consecutive gaps $g_i=t_{i+1}-t_i$ and set the quiet-period threshold to

$$\Delta = c\frac{t_N-t_1}{N-1},\ c\in\{1,4\}. \tag{6}$$

Exponents were obtained on the upper part of each distribution. The size exponent τ is a maximum-likelihood (Clauset et al. 2009) fit of the tail above $S_0 = 20$. The duration exponent α is a Hill fit above the duration that corresponds to $S_0$, taken as the median duration of events with $10 \leq S \leq 40$, so that the two fitting windows cover the similar range of the cascade.

The slope y is the slope of $\ln S$ against $\ln T$ obtained by binning events into six logarithmic size bins and taking the median duration in each bin. For the primary slope, events with $S \geq S_0$ were partitioned into six equal-width intervals on the logarithmic size axis, from $S_0$ to the maximum observed size $S_{\max}$ for each condition. Each bin included its left edge. The final bin also included the right edge. For every nonempty bin we computed its median size and median duration. We fitted $\ln S$ against $\ln T$ ordinary least squares, with equal weight per bin to obtain y. Together with fitted $\alpha$ and $\tau$, the residual $R$ was calculated through $R=\frac{\alpha-1}{\tau-1}-y$. We also estimated the cascade exponent γ by treating each distinct spike template as one unit. In the estimation, we retained avalanches with $s \geq 5$ and γ was taken as the slope of the ordinary least squares regression of $\ln f$ on $\ln s$. Subsequently, we also calculated lnk/lnλ and lnk/lnq.

Results are shown in Table 1. In Table 1, the calculated size–duration slope is y=1.15–1.30, well below the previous mean-field value of y=2 (Harris, 1963; Zapperi et al., 1995; Friedman et al., 2012), and it depends on the quiet period: the finer the event definition, the smaller y.

**Table 1** Calculated identity residual based on public multielectrode datasets (Hornauer 2024).

| Recording | Δ(ms) | $\tau$ | α | y | R | R/y | $\gamma$ | $\frac{\ln k}{\ln \lambda}$ | $\frac{\ln k}{\ln q}$ |
| --- | --- | --- | --- | --- | --- | --- | --- | --- | --- |
| 5210 (Hronauer 2024), c=1 | 0.66 | 1.99 | 2.20 | 1.15 | +0.059 | +0.052 | −0.83 | 1.20 | 1.00 |
| 5210 (Hronauer 2024), c=4 | 2.62 | 1.83 | 2.23 | 1.30 | +0.179 | +0.138 | −0.64 | 1,23 | 0.94 |
| 5213 (Hronauer 2024), c=1 | 0.79 | 2.44 | 2.66 | 1.22 | −0.073 | −0.060 | −0.80 | 1.66 | 2.18 |
| 5213 (Hronauer 2024), c=4 | 3.16 | 1.77 | 2.17 | 1.28 | +0.241 | +0.188 | −0.63 | 1.17 | 0.83 |

Two consequences follow for how avalanche exponents should be reported. First, a power law alone is not evidence of criticality: any $k > 1$, $q > 1$ and $\lambda > 1$ produces one, so it is the exponent values, not the power law, that carry information. Second, the three exponents are not independent: reporting only $\tau$ leaves the check in Eq. (4) unused, and reporting $y$ without $\tau$ and $\alpha$ leaves the relation untestable. The consequence for interpretation is that $\tau - 1$ becomes a ratio of two physiological quantities—the difficulty of escalation and the amplification per step—so that the exponent can be compared across preparations and states in a way that a bare slope cannot. Measuring $k$, $q$, $\lambda$ and $\gamma$ independently — stimulation mapping for $q$, time constants for $\lambda$, pharmacology for $k$, rate–size regression for $\gamma$ — would turn Eq. (4) from a description into a prediction.

In summary, the size exponent in the current theoretical framework measures a balance: how hard it is for a cascade to escalate, divided by how much it grows at each step. Duration enters this balance through the temporal stretch $\lambda$, and it also sets the duration exponent on its own. The crackling relation is simply an identity of this decomposition, and the mean field values ($\tau=3/2$, $\alpha=2$, $y=2$) are not a special tuned point but a family of parameters that all give the same exponents. The practical consequence is that being off criticality has different directions, not one. For example, a system can be off because escalation is too hard — a threshold problem — or because recruitment is too weak — a recruitment problem. In vitro, these different directions can be separated by pharmacology and by manipulating connectivity, which can be exactly what a drug screen needs in order to tell a threshold-acting compound from a recruitment-acting one.